\documentclass{article}
\usepackage{graphicx} 

\usepackage[utf8]{inputenc}
\usepackage[T1]{fontenc}
\usepackage{hyperref}
\usepackage{url}
\usepackage{booktabs}
\usepackage{amsfonts}
\usepackage{nicefrac}
\usepackage{microtype}
\usepackage{xcolor}
\usepackage{amsmath,amssymb,amsfonts}
\usepackage{bm}
\usepackage{multirow}
\usepackage{float}
\usepackage{xcolor}
\usepackage{enumitem}
\usepackage{natbib}
\usepackage{tabularx}
\usepackage{array}
\newcolumntype{Y}{>{\raggedright\arraybackslash}X}

\hypersetup{
    colorlinks=true,
    linkcolor=black,
    citecolor=black,
    urlcolor=blue
}

\title{
    The Representation-Performance Gap: Evaluating Adaptive Internal Representations in Dynamic Multi-Agent Task Allocation
}

\author{Julius Vetter\thanks{Independent Researcher, jvetter2005@gmail.com}}
\date{December 2026}

\begin{document}

\maketitle


\begin{abstract}
    In large heterogeneous multi-agent systems, task allocation becomes a critical problem that involves agent--task fit and task interactions, but the orchestrator's internal representation may be different from the real allocation objective. We ask in which cases assignment-derived adaptation can improve allocation quality compared to a static energy-based formulation and study one mechanism that keeps an internal task-interaction matrix that is initialized from the actual initial task--task interaction graph and from this point on updated only by observation of previous assignments without access to ground truth. The representation of the environment is kept separately from the applied solvers. Our benchmark evaluates five different orchestrator conditions across four simulated scenarios with two solvers (for the energy-based orchestrators) and 20 deterministic seeds using absolute post-perturbation excess energy against an exact reference as our primary metric. In our stationary scenario, adaptation does not perform significantly better or worse than a static energy-based orchestrator. The same applies to a scenario in which a change in agent capabilities is simulated. For simulated changing tasks, the examined adaptation mechanism produces significantly worse assignments; when a change in dependencies between tasks happens, adaptation has lower excess energy, but the contrast is nonsignificant. Interestingly, a secondary diagnostic finds the internal representation of the adaptive orchestrator further away from the external graph. The choice of the solver does not influence the allocation quality significantly in the examined scenarios. Thus the accuracy of the internal representation of external task--task relationships does not directly match allocation quality and the studied mechanism is not uniformly better in the tested settings. The behavior of the mechanism when problem size scales and ablations for different parts of the mechanism are left for future work.
\end{abstract}


\section{Introduction}
In heterogeneous multi-agent systems (HMAS), tasks need to be allocated among agents with different capabilities. Because the agents are heterogeneous, simply assigning every task to the agent that is best suited for that individual task might not be sufficient when there are complex interactions or dependencies between tasks. One could use static assumptions about the environment, which are based on the state of the system at a given time, to account for this; but these might also fail when agent capabilities or task relationships change over time \cite{aziz2022taskallocation, chakraa2023mrta}. A possible solution is orchestration methods that represent the match between an agent and a task but also the interactions and dependencies between tasks. Large language model (LLM) agents are a recent application for explicit orchestration but are only used as an example in this work \citep{guo2024llmmas,li2024llmmas,wu2023autogen,hong2023metagpt}.

Using adaptive methods for orchestration can improve performance but also introduces new risks like the representation of the environment drifting away under noisy conditions or observed signals not representing the actual environment accurately \citep{gama2014conceptdrift}. This study therefore distinguishes between the internal representation for decision making and the external ground-truth interaction graph which is used for initialization and evaluation. The central research question is: \emph{under which environmental conditions does an internally adaptive interaction landscape improve or degrade allocation quality relative to static energy conditions and a conventional baseline?} Specifically, we evaluate four common environmental scenarios.

We perform a controlled empirical characterization of one adaptive update mechanism that keeps and changes an internal interaction matrix $\Theta_t$ and an agent-specific memory vector $\kappa_{a,t}$. The updates happen based on observations derived from own assignments. The two adaptive components are evaluated together as one joined mechanism. Our hypotheses are:
\begin{enumerate}
    \item The benefit of the adaptive interaction representation depends on the extent to which assignment-derived observations reflect changes in the underlying task-interaction structure accurately.
    \item In stationary environments, adaptive updates may cause the internal representation of the environment to drift away from the ground truth, potentially degrading allocation quality.
    \item The effect of environmental changes, such as changes in task and agent characteristics as well as task interactions, depends on how directly these can be detected by the assignment-derived update mechanism.
\end{enumerate}


\section{Related Work}

\subsection{Task Allocation and Dynamic Environments}

Multi-robot and multi-agent task allocation (MRTA) is an established field of research in which the assignment of tasks to heterogeneous agents under global objectives is studied. Earlier taxonomies relate MRTA to combinatorial optimization problems \citep{gerkey2004mrta}. In later studies, interrelated tasks, utilities, additional constraints, temporal effects and ordering are also considered \citep{korsah2013mrta, nunes2017taxonomy}. Existing surveys cover centralized, decentralized, and optimization-based formulations \citep{aziz2022taskallocation,chakraa2023mrta}, and the field of dynamic MRTA also considers changing agents, tasks and environments with replanning and repeated allocation \citep{seenu2020dynamic,choudhury2022dynamic}. Previous adaptive approaches also use execution feedback for improving future allocations \citep{emam2020adaptive}. The problem setting on which the examined mechanism operates is already established and relevant.

\subsection{Optimization and Interaction Landscapes}

As already mentioned, task allocation in heterogeneous multi-agent systems (HMAS) can be treated as a combinatorial optimization problem. For solving it, prior MRTA work establishes different methods, heuristics, metaheuristics as well as centralized and market-based approaches \citep{gerkey2004mrta,aziz2022taskallocation,chakraa2023mrta}. Dependencies have been modeled with task precedence or cross-schedule constraints \citep{korsah2013mrta,nunes2017taxonomy,ferreira2024crossschedule}. Additionally, coordination graphs can factorize joint value functions for multiple agents into pairwise interactions \citep{boehmer2020dcg}. Recent work also covers the adaptation of task-aware coordination structures \citep{peng2026tactic}. \cite{niu2026morph} introduces MORPH, which learns using a pairwise agent-preference matrix based on co-occurrence and execution feedback. This is closely related, but unlike MORPH, the mechanism examined here uses an explicit energy function, mainly modeling dependencies between tasks (updated from own assignments) and agent capabilities. Dependencies between tasks and adaptive coordination already exist as research directions; however, their specific representations and objectives usually differ from the energy-based task-interaction model that we examine.

Energy has also been incorporated into MRTA, for example through energy-dependent bidding and allocation costs \citep{kaleci2012energybids}, as well as dynamic allocation methods that consider robot energy requirements and adaptive recharging thresholds \citep{bagchi2024dynamicenergy}. In these approaches, energy primarily refers to physical energy consumption and availability. This is different from the mechanism studied here, which uses an explicit energy function for representing different aspects of allocation and not physical energy.

On this energy function, two established solvers for minimizing the energy operate. By keeping the formulation separate from the applied solver, we can compare the mechanism under different solver configurations. We use two established solvers: greedy search and simulated annealing \citep{kirkpatrick1983annealing}.

\subsection{LLM-Agents}

MRTA is increasingly relevant to multi-agent frameworks in which agents are based on LLMs and take on different roles. Coordination, communication, and planning are often managed by specialized agents. In frameworks such as AutoGen and MetaGPT, these orchestration mechanisms are made explicit \citep{guo2024llmmas,li2024llmmas,wu2023autogen,hong2023metagpt}. This is a recent and relevant application context for mechanisms like the one evaluated here, but it is not part of our primary evaluation. We include an example implementation with LLM calls in this paper's code repository.

\subsection{Positioning}
We examine a specific energy-based allocation mechanism for MRTA with the internal task-interaction representation $\Theta_t$ and agent-specific memory $\kappa_{a,t}$ being updated together based on the orchestrator's own previous assignments. The resulting allocation quality is then evaluated across four controlled environmental scenarios. The contribution is the formulation and empirical characterization of the tested mechanism compared to a static version and a conventional baseline.


\section{Problem and Adaptive Mechanism}

\subsection{Allocation Problem and External Interaction Structure}

At decision step $t$, there are $N$ heterogeneous agents and $M$ tasks. Agent capabilities and task requirements are represented by $d$-dimensional embeddings $s_{a,t},c_{i,t}\in\mathbb{R}^d$. In the assignment matrix $X_t\in\{0,1\}^{N\times M}$, $X_{ai,t}=1$ is true when agent $a$ is assigned to task $i$. Every task can only be assigned to one agent while one agent can of course work on multiple tasks. Therefore, the feasible set of possible assignment matrices is
\begin{equation}
    \mathcal{X}=\left\{X\in\{0,1\}^{N\times M}\,\middle|\,\sum_{a=1}^{N}X_{ai}=1\;\forall i\right\}.
\end{equation}
In the environment, a ground-truth interaction matrix $\Theta^{\mathrm{gt}}_t\in\mathbb{R}^{M\times M}$ is specified, which determines how external evaluation favors or penalizes co-assignment of tasks and may change over time depending on the scenario. It initializes the internal representation at $t=0$ and is then only used for evaluation; after initialization, $\Theta^{\mathrm{gt}}_t$ is never available for any evaluated orchestrator.

\subsection{Internal State and Energy Landscape}

The orchestrator's internal state is
\begin{equation}
    \mathcal{S}^{\mathrm{int}}_t=\{\Theta_t,\kappa_{1,t},\ldots,\kappa_{N,t}\}.
\end{equation}
$\Theta_t\in\mathbb{R}^{M\times M}$ is the internal interaction representation used by the energy function at decision time. It is initialized from the initial ground-truth structure, $\Theta_0=\Theta^{\mathrm{gt}}_0$, then held fixed or updated from assignments. It is different from both the external ground-truth graph $\Theta^{\mathrm{gt}}_t$ and from the complete internal energy landscape $E_t(X)$, which is used to compute it. Each agent is assigned a memory vector which depends on the assignment history of the agent $\kappa_{a,t}\in\mathbb{R}^d$; therefore it is not necessarily an accurate estimate of true capability. All tested conditions initialize $\kappa_{a,0}=\mathbf{0}$.

An orchestrator-internal energy landscape maps each feasible assignment $X\in\mathcal{X}$ to the function
\begin{equation}
E_t(X)=E_{\mathrm{assign},t}(X)+E_{\mathrm{inter},t}(X)+E_{\mathrm{cost},t}(X)+E_{\mathrm{risk},t}(X).
\end{equation}
The added components encode agent--task fit, internal task interactions, assignment costs, and predicted risk. While the individual components could of course be weighted, the benchmark uses unit weights for each summand. $E_t(X)$ is the central internal decision objective; it is distinct from the internal interaction representation $\Theta_t$, the external ground-truth graph $\Theta^{\mathrm{gt}}_t$, and external evaluation energy.

\paragraph{Assignment energy.}

\begin{equation}
E_{\mathrm{assign},t}
=
\frac{1}{NM}
\sum_{a,i}
X_{ai,t}
\left(
\lVert s_{a,t}-c_{i,t}\rVert^2
-
\lambda_{\mathrm{align}}s_{a,t}^{\top}c_{i,t}
-
\lambda_{\mathrm{memory}}s_{a,t}^{\top}\kappa_{a,t}
\right).
\end{equation}

In this equation, $\lVert s_{a,t}-c_{i,t}\rVert^2$ is the semantic mismatch between an agent and a task. We penalize assignments when embeddings are far apart from each other. $\lambda_{\mathrm{align}}s_{a,t}^{\top}c_{i,t}$ then rewards directional alignment between the capability of the agent and the requirements of the task while $\lambda_{\mathrm{memory}}s_{a,t}^{\top}\kappa_{a,t}$ is quite similar but uses the learned internal memory $\kappa_{a,t}$ instead of the static capability vector and can therefore be influenced by previous assignments. At initialization, this last term is inactive ($\kappa_{a,0}=\mathbf{0}, \forall a$) and only gets activated once $\kappa$ changes. The evaluation benchmark sets $\lambda_{\mathrm{align}} = 0.5$ and $\lambda_{\mathrm{memory}} = 0.5$.

\paragraph{Interaction energy.}

\begin{equation}
E_{\mathrm{inter},t}
=
-\frac{1}{NM}
\sum_{i<j}
\Theta_{ij,t}
\sum_a X_{ai,t}X_{aj,t}
\end{equation}

Here, $\sum_a X_{ai,t}X_{aj,t}$ serves as an indicator for whether the tasks $i$ and $j$ are assigned to the same agent and the internal matrix $\Theta_t$ therefore decides whether co-assignment is penalized or favored. If interaction values are positive, the overall energy gets reduced; otherwise, it increases. This term couples task assignments to each other and is therefore the most direct mechanism through which the internal interaction representation can change the optimization landscape used for making orchestration decisions. A static representation keeps $\Theta_t=\Theta_0$ whereas an adaptive landscape updates $\Theta_t$ throughout all episodes.

\paragraph{Assignment-cost energy.}

\begin{equation}
E_{\mathrm{cost},t}
=
\frac{1}{NM}
\sum_{i,j}
C_{ij,t}(X_t^\top X_t)_{ij}.
\end{equation}

In this term, $C_t$ is the task-pair assignment cost matrix used by the internal energy function. Under the one-agent-per-task assignment constraint, the entry $(X_t^\top X_t)_{ij} = \sum_a X_{ai,t}X_{aj,t} \in \{0,1\}$ indicates whether task pair $(i,j)$ is co-assigned to the same agent, coupling the pairwise cost with the resulting allocation decision. The costs evaluated with this term are entirely independent of any adaptive components such as $\Theta_t$.

In the evaluation benchmark, $C_t$ is scenario-specific and is not learned -- neither from internal observation nor from external feedback. The cost term therefore is conceptually different from the adaptive interaction mechanism.

\paragraph{Risk energy.}

\begin{equation}
p_{ai,t}
=
\sigma
\left(
\frac{
W_{\mathrm{risk}}^\top
[s_{a,t};c_{i,t};\kappa_{a,t}]
}{
\sqrt{d}
}
\right).
\end{equation}

This is the internally predicted suitability/success probability for assigning task $i$ to agent $a$. For the prediction, the current agent embedding, task embedding, and the agent-specific memory state are used. The risk weights $W_{\mathrm{risk}}^\top$ are seed specific and random in the benchmark.

\begin{equation}
E_{\mathrm{risk},t}
=
-\frac{1}{NM}
\sum_{a,i}
X_{ai,t}
\log(p_{ai,t}+\epsilon).
\end{equation}

This term penalizes assignments with low internally predicted probability. Memory therefore affects both assignment and risk energies, while the risk predictor remains distinct from the task-interaction matrix. The predictor belongs to the decision-time model. External performance is evaluated with $\kappa=0$ and the current ground-truth interaction graph, not with the adaptive internal state.

\subsection{Assignment-Derived Adaptation}

The adaptive update is computed only after assignment $X_t$ and first affects episode $t+1$. Its memory update is
\begin{equation}
\kappa_{a,t+1}
=
(1-\eta_{\mathrm{memory}})\kappa_{a,t}
+
\eta_{\mathrm{memory}}
\operatorname{mean}_{i:X_{ai,t}=1}
(p_{ai,t}c_{i,t}).
\end{equation}

$\kappa_{a,t}$ is agent-specific and updated from the tasks assigned to agent $a$. It is assignment-history-dependent internal memory used by the energy function, not a validated capability estimate. The update averages the current task embeddings weighted by their internally predicted probabilities $p_{ai,t}$; as an exponential moving average, recent observations influence it more than earlier states. 

In case an agent receives no task in a given episode, we simply apply a small decay to its memory instead of doing the assignment-based update:
\begin{equation}
    \kappa_{a,t+1}=(1-0.1\eta_{\mathrm{memory}})\kappa_{a,t}.
\end{equation}
The evaluation benchmark uses $\eta_{\mathrm{memory}}=0.05$. The adaptive mechanism performs this memory update as well as the $\Theta$ update below; their separate effects are not identified.

As with the task--task interaction matrix, the agent memory also does not receive any external performance feedback or access to the ground-truth after initialization. The resulting memory is used in both the assignment-energy and risk-energy evaluations.

\paragraph{Interaction update.}

The observed co-assignment matrix $C^{\mathrm{obs}}_t$ (to be distinguished from the pairwise cost matrix $C_t$) can be defined as:

\begin{equation}
C^{\mathrm{obs}}_t
=
\operatorname{offdiag}(X_t^\top X_t).
\end{equation}

Also, the adaptive interaction representation is updated as follows:

\begin{equation}
\Theta_{t+1}
=
(1-\eta_\Theta)\Theta_t
+
\eta_\Theta C^{\mathrm{obs}}_t.
\end{equation}

Here, $X_t^\top X_t$ counts which task pairs are assigned to the same agent in episode $t$. These observed co-assignment counts provide unnormalized co-assignment signals based on the assignment matrix, without directly estimating continuous ground-truth interaction weights or learning negative interactions. Again, the update is an exponential moving average with learning rate $\eta_\Theta$. The evaluation benchmark sets $\eta_\Theta=0.10$. Since $X_t^\top X_t$ is symmetric, $\Theta_{ij}=\Theta_{ji}$ is preserved without an explicit symmetrization step, and the off-diagonal operation guarantees a zero diagonal after the update. $\Theta_t$ is used to generate the assignment $X_t$; only after the assignment has been produced is $\Theta_{t+1}$ computed. The update cannot retroactively change the energy landscape that generated its observation: the updated representation first affects the optimization problem at episode $t+1$ and not within the episode when it was observed.

The interaction matrix starts at $\Theta_0=\Theta^{\mathrm{gt}}_0$ and all memory vectors start at $\kappa_{a,0}=\mathbf{0}$. This shared initialization provides comparable preconditions; the study does not test discovery of the initial graph from scratch. Episode $t$ uses $(\Theta_t,\kappa_t)$ and, only after the assignment is produced, computes the update for episode $t+1$.

\subsection{Information Boundary and Static Comparison}

We evaluate one adaptive and one static condition with "static" meaning that $\Theta_t=\Theta_0$ and $\kappa_{a,t}=\mathbf{0}$ at all times. In the adaptive condition these two components are updated together as described. Both conditions use the energy formulation introduced above. After being initialized, no condition has access to the ground-truth interaction structure, future assignments or future inputs. The current assignment status, tasks, agents and other problem inputs remain available for all tested conditions. For evaluation, the ground-truth is used and not the orchestrator's internal energy. No orchestrator optimizes specifically for the applied metrics.


\section{Benchmark and Evaluation Design}

\subsection{Conditions and Solvers}

Table~\ref{tab:conditions} summarizes the five evaluated conditions. We perform a static/adaptive-by-solver comparison (B1--B4). Additionally, all energy-based conditions are compared with a conventional baseline (B0). B0 assigns independently and performs zero energy evaluations; B1--B4 use at most 500 energy evaluations per episode.

\begin{table}[H]
\centering
\caption{Five benchmark conditions.}
\label{tab:conditions}
\begin{tabularx}{\linewidth}{@{}l l >{\raggedright\arraybackslash}X >{\raggedright\arraybackslash}X@{}}
\toprule
ID & Landscape & Solver & Description \\
\midrule
B0 & -- & Conventional Greedy & Independent capability/risk assignment \\
B1 & Static & Energy Greedy & Static energy landscape \\
B2 & Static & Simulated Annealing & Static energy landscape \\
B3 & Adaptive & Energy Greedy & Adaptive energy landscape \\
B4 & Adaptive & Simulated Annealing & Adaptive energy landscape \\
\bottomrule
\end{tabularx}
\end{table}

B0 independently assigns each task to the agent minimizing $U_{\mathrm{conv}}(a,i)=U_{\mathrm{cap}}(a,i)+U_{\mathrm{risk}}(a,i)$. This combines the squared embedding distance, alignment, and predicted assignment risk with memory fixed at zero. In contrast to the other conditions, it does not optimize assignments globally and has no $\Theta$ or $\kappa$ components; like the other conditions, it has no access to ground truth after initialization, future inputs, reference outputs, or external feedback. B0 is therefore a formulation-level baseline, not an ablation or a solver comparison. On the two energy formulation variants, two solvers are applied:

\paragraph{Energy Greedy.} A deterministic best-improvement local search that chooses and applies the best improving feasible move that reassigns one task to another agent and stops when no improvement is available or the 500-evaluation budget is exhausted. It operates on the same energy landscape as simulated annealing, the other solver.

\paragraph{Simulated Annealing.} This common stochastic metaheuristic follows the classical formulation \citep{kirkpatrick1983annealing}. It starts each episode from a deterministic round-robin assignment and generates neighbors by one-task reassignment. Improving moves are always accepted; worsening moves follow the Metropolis criterion. Temperature is reset to $T_{\mathrm{init}}=1.0$ each episode and decreases as $T\leftarrow\max(T_{\min},0.95T)$ with $T_{\min}=0.01$. Like the other solver it is limited to at most 500 energy evaluations per episode; a pseudorandom generator is used which depends on the benchmark seed and the episode. The schedule and evaluation budget are choices for this experiment and not taken from \cite{kirkpatrick1983annealing}.

 Comparisons between B1/B2 and B3/B4 consider the two solvers within the static and adaptive formulations, respectively. On the other hand, comparisons across static and adaptive conditions use the same solver.

\subsection{Environmental Scenarios}

The four scenarios are specific benchmark constructions, and (although they are common scenarios) not a complete taxonomy of all cases of environmental change which might occur in HMAS. Stationary has no change. Capability Drift swaps the capabilities of agents 0 and 1 and leaves everything else (including the interaction graph) unchanged. Task Shift adds $+1.5$ to every coordinate of every task embedding, performing a deterministic translation and not completely resampling the distribution. Dependency Change replaces five unit-weight adjacent pairs $(0,1),(2,3),(4,5),(6,7),(8,9)$ with ten unit-weight stride-2 pairs $(i,(i+2)\bmod M)$ for $i=0,\ldots,M-1$, changing both topology and positive-edge count in the ground-truth interaction. Table~\ref{tab:scenarios} summarizes all scenario constructions.

\begin{table}[H]
\centering
\caption{Controlled environmental scenarios used in the benchmark.}
\label{tab:scenarios}
\begin{tabularx}{\textwidth}{lYY}
\toprule
Scenario & Perturbation at episode 25 & External interaction graph \\
\midrule
Stationary & None & Unchanged \\
Capability Drift & Swap capabilities of agents 0 and 1 & Unchanged \\
Task Shift & Add $+1.5$ to every task-embedding coordinate & Unchanged \\
Dependency Change & 5 adjacent pairs to 10 stride-2 pairs & Topology and positive edge count change \\
\bottomrule
\end{tabularx}
\end{table}

\begin{figure}[H]
\centering
\includegraphics[width=\linewidth]
{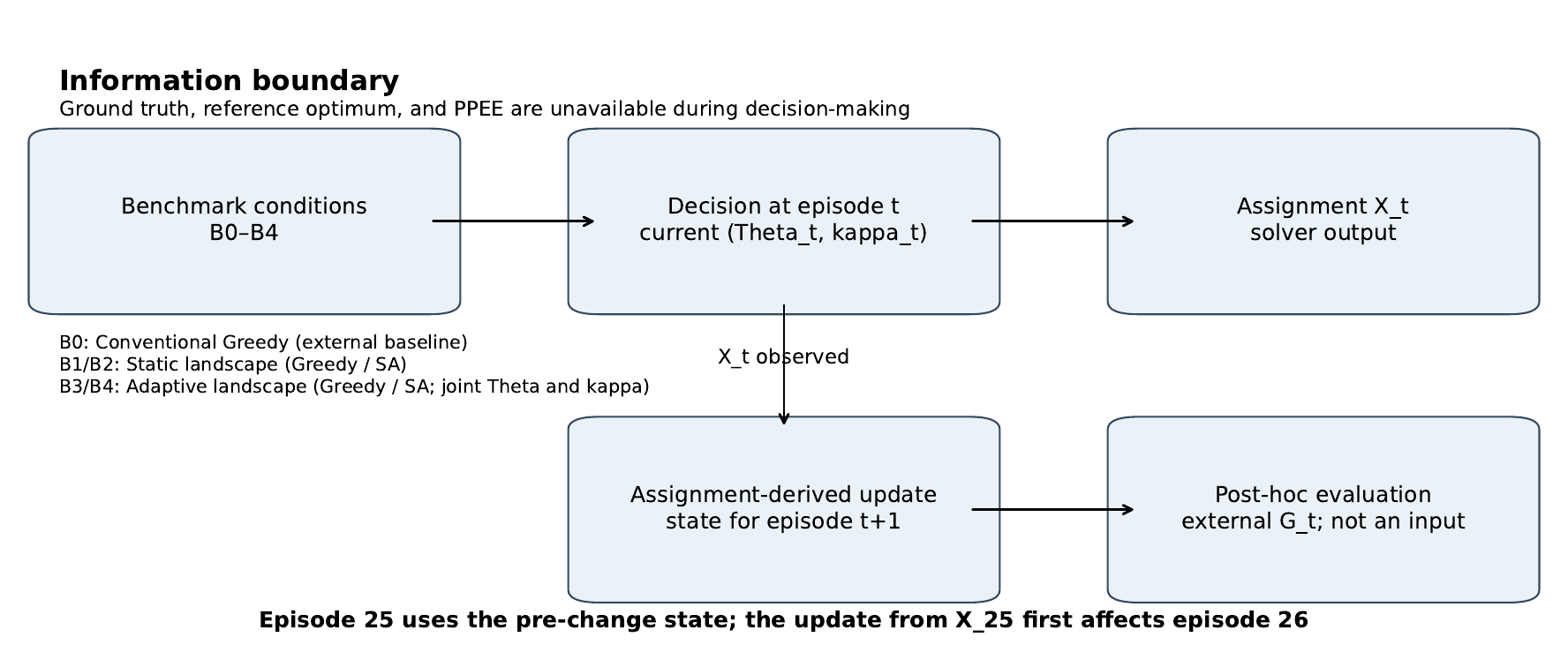}
\caption{Experimental design and information boundary. The decision at episode
$t$ uses the current internal state $(\Theta_t,\kappa_t)$; the
update from $X_t$ first affects the decision at episode $t+1$. Ground truth,
the reference optimum, and benchmark metrics are used only afterwards for evaluation.}
\label{fig:experimental_design}
\end{figure}

Figure~\ref{fig:experimental_design} summarizes the temporal protocol and information boundary. The Capability Drift and Task Shift scenarios vary other problem inputs (as already described in detail) while leaving the graph unchanged; Dependency Change alters the ground-truth interaction graph itself. This selection of scenarios is motivated by previously studied dynamic allocation settings which involve changing agents, tasks, and relations \citep{lerman2006dynamic,choudhury2022dynamic}.

\subsection{Design Matrix and Temporal Protocol}

We evaluate five conditions under four scenarios using 20 seeds (42--61). This results in a total of 400 runs with 50 episodes per run (20,000 episodes total). The same scenario and seed always lead to the same environmental scenario. If trajectories diverge it is thus because of either a formulation-level or solver difference. B1 -- B4 are only allowed to perform at most 500 energy evaluations per episode; B0 performs zero because it is not energy-based. The problem dimensions are $N=5$ agents, $M=10$ tasks, and embedding dimension $d=8$.

Each run has 50 allocation episodes $t_i$ with indices starting at 0. If there is a perturbation in the scenario, it is applied at episode 25; the stationary scenario has no perturbation, and all others do. The environmental change happens before the orchestrators compute their decisions at episode 25, for which the pre-change state ($\Theta_{25},\kappa_{25}$) is used; the orchestrators can react to the change from episode 26 onwards.

\subsection{Metrics and Reference Optimization}

\paragraph{Primary metric.} As the primary metric we use Post-Perturbation Excess Energy (PPEE), which represents the absolute energy difference between the optimal assignments and those computed by the orchestrator. The underlying energy functions used for evaluation are the same for each assignment. Instead of the internal interaction graph, the ground-truth $G_t=\Theta^{\mathrm{gt}}_t$ and $\kappa=0$ are used for evaluation. This results in the internal energy not affecting evaluation. For episodes 25--34,
\begin{equation}
   \mathrm{PPEE}_t=\max\bigl(0,\,E_{\mathrm{ext}}(X_t;G_t,\kappa=0)-E^*\bigr),\qquad
   \mathrm{PPEE}_{10}=\frac{1}{10}\sum_{t=25}^{34}\mathrm{PPEE}_t.
\end{equation}
PPEE$_{10}$ is absolute and measures an energy difference, not task success. We do not actually execute tasks in the benchmark. A lower PPEE$_{10}$ value is better. If it is zero, the evaluated energy (based on the orchestrator's assignments) reaches the reference optimum in every episode of the evaluation window.

\paragraph{Reference optimization.} As the evaluation reference, we compute one exact solution for each scenario/seed combination $E^*$ using ILP on the episode-25 instance of the ground-truth landscape ($\kappa=0$, $\Theta=G_{25}$). This reference solution is then used for evaluating all five conditions, although it is unavailable to them at decision time. The quadratic term uses auxiliary binary variables $Y_{a,ij}=X_{a,i}X_{a,j}$ (McCormick/Fortet linearization); HiGHS solves the resulting MILP under a 10-second limit. Because each changed instance remains fixed after episode 25, the reference applies across episodes 25--34 (and throughout Stationary). The clamp at zero only guards floating-point artifacts.

\paragraph{Secondary diagnostics.} The benchmark logs the internal energy $E_t(X)$ separately from external energy computed from $(G_t,\kappa=0)$. The reported secondary diagnostic metrics are the representation error $\lVert\Theta_t-G_t\rVert_F$, the representation norm $\lVert\Theta_t\rVert_F$ and assignment churn $\frac12\sum_{a,i}|X_{ai,t}-X_{ai,t-1}|$. We also track changes in $\Theta$ and $\kappa$ as well as cumulative excess energy (CEE), the immediate performance drop at episode 25, pre/post baselines, late-window variability and load balance. The computed recovery time is zero for all runs when a 10\% tolerance threshold is applied. This does not necessarily imply immediate recovery in all cases, but recovery time has only limited use for comparing conditions under the evaluated scenarios. We pre-specify three contrast families to which confirmatory inference is limited. For other diagnostics, we do not apply multiplicity correction.


\subsection{Statistical Analysis}

For all statistical analyses, we take paired observations from the 20 matched seeds. Additionally, exact paired sign-flip tests are used for evaluation of the pre-specified condition contrasts. Holm--Bonferroni correction is used to control the family-wise error rate. We apply it separately within all contrast families. Finally, we report the results as adjusted p-values along with the 95\% confidence intervals and the estimated effect size. Because the study is benchmark-oriented and exploratory, we prioritize and emphasize effect magnitude and uncertainty over binary significance decisions and we do not perform any separate tests for interaction effects.

\section{Primary Results}

\begin{figure}[H]
\centering
\includegraphics[width=0.95\linewidth]
{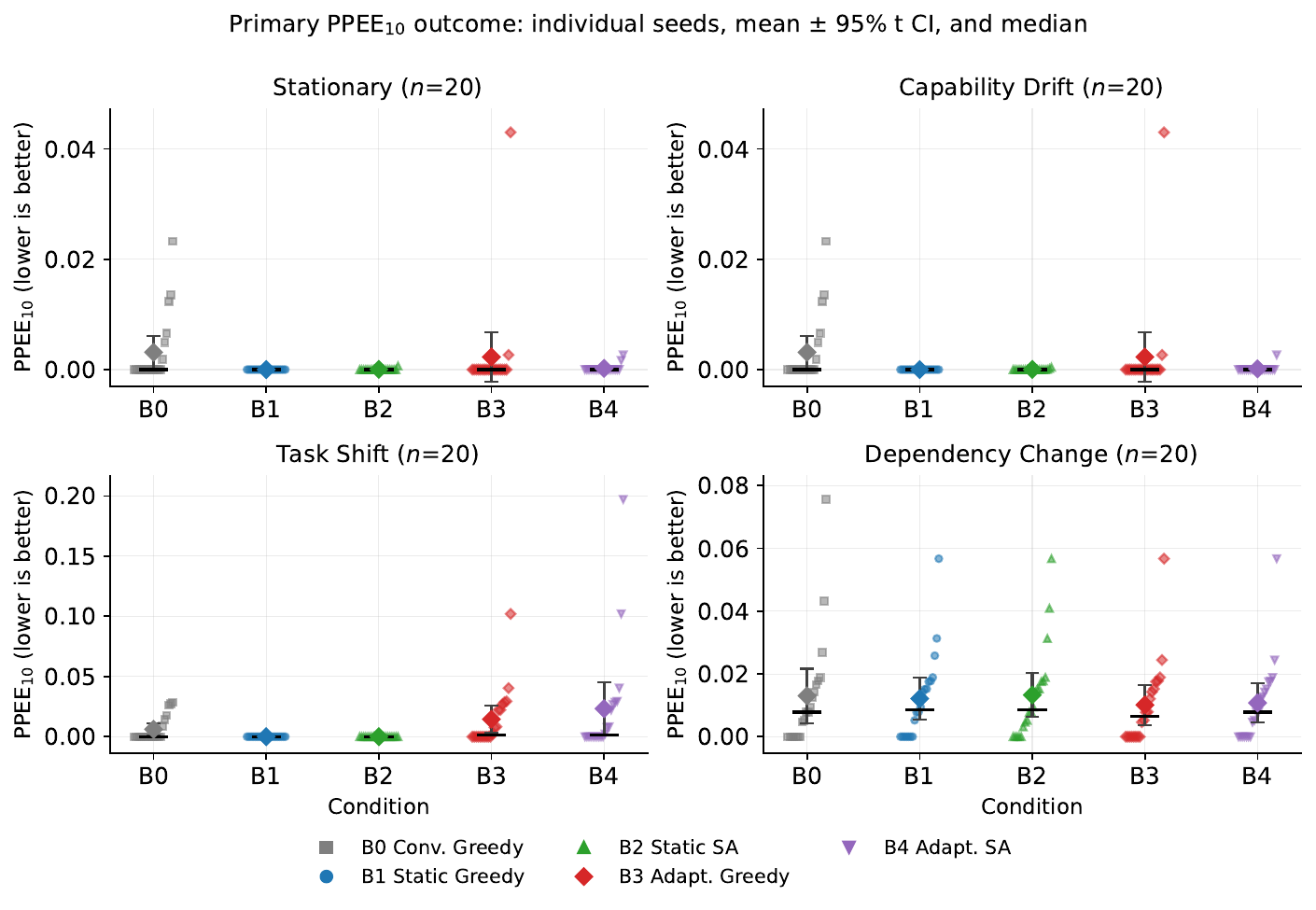}
\caption{
Primary PPEE$_{10}$ results for the five benchmark conditions and the four
environmental scenarios. Dots are the 20 individual seeds, the diamond is the
mean with its 95\% confidence interval, and the horizontal dash is the median.
Lower values are better; the y-axis range varies between panels. The condition labeling is the same in all panels.
}
\label{fig:main_ppee}
\end{figure}

\begin{figure}[H]
\centering
\includegraphics[width=0.95\linewidth]
{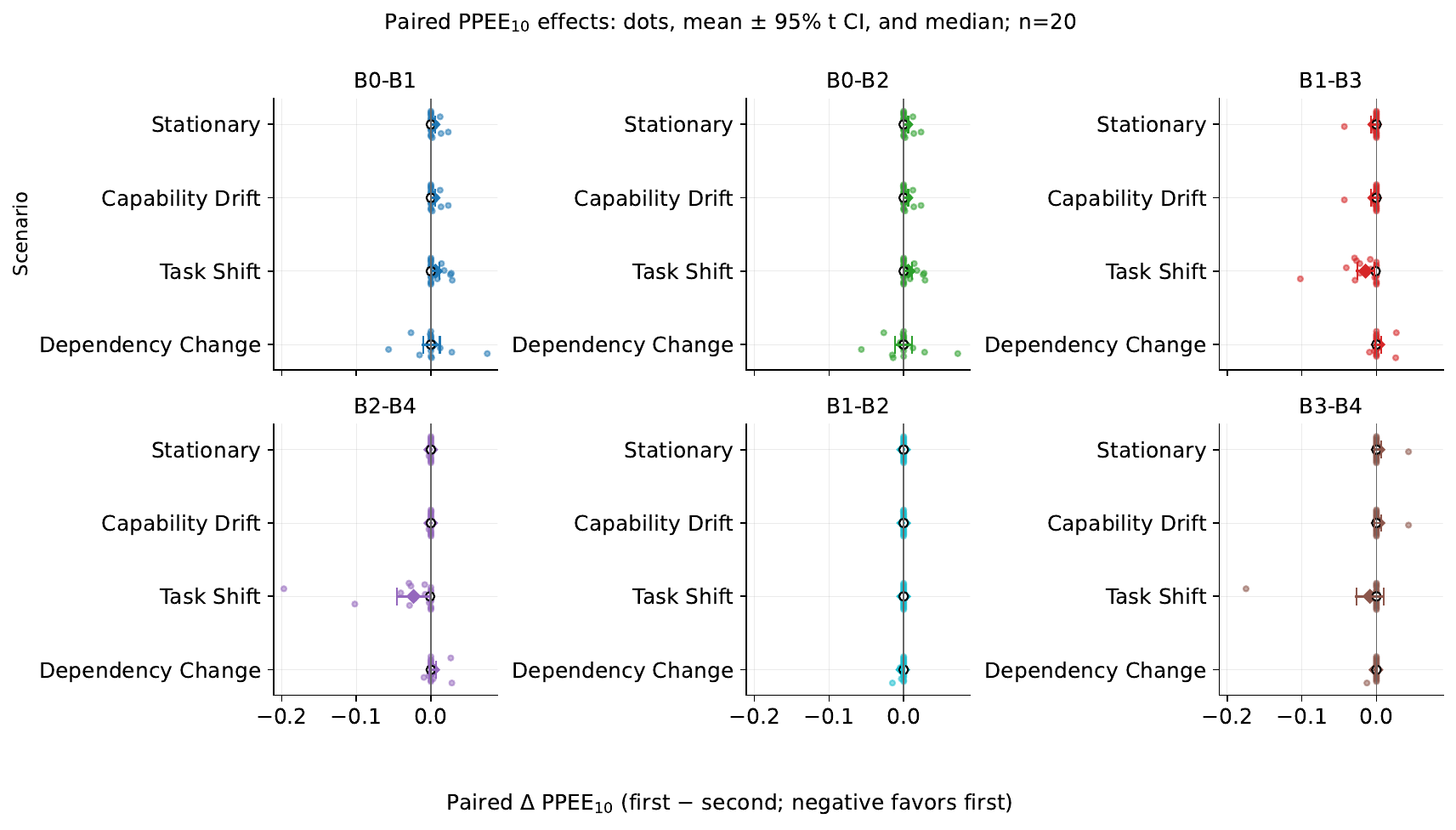}
\caption{
Per-seed paired differences of PPEE$_{10}$ for all six pre-specified primary contrasts (first minus second condition), one row per scenario. Dots are the
20 paired seeds, the diamond is the paired mean with its 95\% $t$-based
confidence interval, and the open circle is the median. Negative values mean
that the first-listed condition has the lower PPEE$_{10}$.
}
\label{fig:paired_effects}
\end{figure}

Our central finding is that assignment-derived adaptation is not uniformly beneficial. Figure~\ref{fig:main_ppee} and Figure~\ref{fig:paired_effects} visualize the distributions of the primary outcome and the paired contrasts. PPEE$_{10}$ shows no statistically significant difference under Stationary and Capability Drift after Holm correction, is significantly higher under Task Shift, and is directionally lower but not statistically significant under Dependency Change with the adaptive mechanism compared to the static mechanism with the same solver.

\subsection{Adaptation comparisons}

In Table~\ref{tab:primary_comparisons}, we show the paired difference, calculated as Condition A minus Condition B (static minus adaptive). Lower PPEE$_{10}$ indicates better allocation quality. Thus, if the difference is negative, the adaptive mechanism produced the higher excess energy and therefore performed worse. Similarly, a positive difference means that adaptation improved allocation quality compared to the static mechanism.

In the stationary scenario, the static conditions produce mean PPEE$_{10}$ values of 0.0000 (greedy) and 0.000033 (SA) compared to 0.0023 and 0.0002 with adaptation enabled. This results in mean differences of $-0.0023$ (95\% CI $[-0.0068,\,0.0022]$, $d_z=-0.24$) for B1--B3 and $-0.0002$ (CI $[-0.0005,\,0.0001]$, $d_z=-0.26$) for B2--B4. Neither comparison is statistically significant after Holm correction within the family (adjusted $p=1.0000$). In the capability drift scenario, a similar pattern is observed with mean differences of $-0.0023$ for B1--B3 (CI $[-0.0068,\,0.0022]$, $d_z=-0.24$) and $-0.0001$ for B2--B4 (CI $[-0.0004,\,0.0002]$, $d_z=-0.17$), with no statistically significant difference after Holm correction (adjusted $p=1.0000$). In the task shift scenario, adaptive methods show significantly higher PPEE$_{10}$ than their static counterparts ($-0.0145$, CI $[-0.0259,\,-0.0031]$, $d_z=-0.59$ for B1--B3, and $-0.0232$, CI $[-0.0455,\,-0.0009]$, $d_z=-0.49$ for B2--B4). Both comparisons remain statistically significant after Holm correction (adjusted $p=0.0156$).

The dependency change scenario is the only one where mean PPEE$_{10}$ is lower under adaptation, by $0.0020$ for B1--B3 (CI $[-0.0020,\,0.0060]$, $d_z=0.24$) and $0.0025$ for B2--B4 (CI $[-0.0016,\,0.0067]$, $d_z=0.28$) compared to static. Still, neither comparison is statistically significant after correction (adjusted $p=1.0000$; paired intervals include zero). Thus, no statistically significant benefit of adaptation can be measured under the tested scenarios.

\subsection{Formulation-level comparisons}

The mean PPEE$_{10}$ value of the formulation-level baseline B0 (greedy search; not energy-based) exceeds those produced by B1 and B2 (static energy-based) in the scenarios Stationary, Capability Drift, and Task Shift. The resulting raw $p$-values are approximately $0.03125$; $p=0.25$ after applying Holm correction. In Dependency Change, no statistically significant difference can be measured. The exact estimates for the contrasts with adjusted $p$-values can be seen in Table~\ref{tab:primary_comparisons}.

\subsection{Solver comparisons}

In all eight contrasts where the energy formulation is the same and only the solver changes, the observed differences are not statistically significant; the largest absolute mean difference is $0.0087396$ (in Task Shift B3--B4). All adjusted $p$-values are $p=1$. This does not mean that a greedy solver always performs as well as simulated annealing (or vice versa), but only that there was no statistically significant difference in the tested scenarios and configurations.

\begin{table}[H]
\centering
\small
\setlength{\tabcolsep}{3pt}
\caption{Primary scenario-wise comparisons of PPEE$_{10}$ ($n=20$ paired seeds each).
Mean difference is condition A minus condition B; positive values favor B.
CI: paired 95\,\% $t$-interval for the mean difference. $p_{\mathrm{raw}}$: two-sided
exact sign-flip test over all $2^{20}$ sign patterns, with $p=k/2^{20}$;
$p_{\mathrm{Holm}}$: Holm-adjusted within family (8 tests).
The p-values are rounded outputs of the final exact-enumeration analysis.}
\label{tab:primary_comparisons}
\resizebox{\linewidth}{!}{%
\begin{tabular}{llrrlrr}
\toprule
Scenario & Comp. & Mean A / Mean B & Diff & 95\,\% CI & $d_z$ & $p_{\mathrm{raw}}$ / $p_{\mathrm{Holm}}$ \\
\midrule
\multicolumn{7}{l}{\emph{Formulation family}} \\
Stationary        & B0--B1 & 0.0031 / 0.0000 & $+0.0031$ & $[0.0002,\,0.0061]$   & $0.50$  & 0.0313 / 0.2500 \\
Capability Drift  & B0--B1 & 0.0031 / 0.0000 & $+0.0031$ & $[0.0002,\,0.0061]$   & $0.50$  & 0.0313 / 0.2500 \\
Task Shift        & B0--B1 & 0.0061 / 0.0000 & $+0.0061$ & $[0.0012,\,0.0111]$   & $0.58$  & 0.0313 / 0.2500 \\
Dependency Change & B0--B1 & 0.0130 / 0.0121 & $+0.0009$ & $[-0.0103,\,0.0120]$  & $0.04$  & 0.8594 / 1.0000 \\
Stationary        & B0--B2 & 0.0031 / 0.0000 & $+0.0031$ & $[0.0002,\,0.0060]$   & $0.49$  & 0.0313 / 0.2500 \\
Capability Drift  & B0--B2 & 0.0031 / 0.0000 & $+0.0031$ & $[0.0001,\,0.0061]$   & $0.49$  & 0.0313 / 0.2500 \\
Task Shift        & B0--B2 & 0.0061 / 0.0000 & $+0.0061$ & $[0.0012,\,0.0111]$   & $0.58$  & 0.0313 / 0.2500 \\
Dependency Change & B0--B2 & 0.0130 / 0.0133 & $-0.0003$ & $[-0.0113,\,0.0108]$  & $-0.01$ & 0.9414 / 1.0000 \\
\midrule
\multicolumn{7}{l}{\emph{Adaptation family}} \\
Stationary        & B1--B3 & 0.0000 / 0.0023 & $-0.0023$ & $[-0.0068,\,0.0022]$ & $-0.24$ & 0.5000 / 1.0000 \\
Capability Drift  & B1--B3 & 0.0000 / 0.0023 & $-0.0023$ & $[-0.0068,\,0.0022]$ & $-0.24$ & 0.5000 / 1.0000 \\
Task Shift        & B1--B3 & 0.0000 / 0.0145 & $-0.0145$ & $[-0.0259,\,-0.0031]$ & $-0.59$ & 0.0020 / 0.0156 \\
Dependency Change & B1--B3 & 0.0121 / 0.0101 & $+0.0020$ & $[-0.0020,\,0.0060]$  & $0.24$ & 0.5000 / 1.0000 \\
Stationary        & B2--B4 & 0.0000 / 0.0002 & $-0.0002$ & $[-0.0005,\,0.0001]$ & $-0.26$ & 0.5000 / 1.0000 \\
Capability Drift  & B2--B4 & 0.0000 / 0.0001 & $-0.0001$ & $[-0.0004,\,0.0002]$ & $-0.17$ & 1.0000 / 1.0000 \\
Task Shift        & B2--B4 & 0.0000 / 0.0232 & $-0.0232$ & $[-0.0455,\,-0.0009]$ & $-0.49$ & 0.0020 / 0.0156 \\
Dependency Change & B2--B4 & 0.0133 / 0.0108 & $+0.0025$ & $[-0.0016,\,0.0067]$  & $0.28$  & 0.3125 / 1.0000 \\
\midrule
\multicolumn{7}{l}{\emph{Solver family}} \\
Stationary        & B1--B2 & 0.0000 / 0.0000 & $-3.3{\cdot}10^{-5}$ & $[-0.0001,\,0.0000]$  & $-0.22$ & 1.0000 / 1.0000 \\
Capability Drift  & B1--B2 & 0.0000 / 0.0000 & $-3.2{\cdot}10^{-5}$ & $[-0.0001,\,0.0000]$  & $-0.32$ & 0.2500 / 1.0000 \\
Task Shift        & B1--B2 & 0.0000 / 0.0000 & $0$      & $[0,\,0]$             & ---     & 1.0000 / 1.0000 \\
Dependency Change & B1--B2 & 0.0121 / 0.0133 & $-0.0011$ & $[-0.0028,\,0.0005]$ & $-0.33$ & 0.2500 / 1.0000 \\
Stationary        & B3--B4 & 0.0023 / 0.0002 & $+0.0021$ & $[-0.0024,\,0.0066]$  & $0.21$  & 1.0000 / 1.0000 \\
Capability Drift  & B3--B4 & 0.0023 / 0.0001 & $+0.0022$ & $[-0.0024,\,0.0067]$  & $0.22$  & 1.0000 / 1.0000 \\
Task Shift        & B3--B4 & 0.0145 / 0.0232 & $-0.0087$ & $[-0.0270,\,0.0096]$  & $-0.22$ & 1.0000 / 1.0000 \\
Dependency Change & B3--B4 & 0.0101 / 0.0108 & $-0.0006$ & $[-0.0020,\,0.0007]$ & $-0.22$ & 1.0000 / 1.0000 \\
\bottomrule
\end{tabular}%
}
\end{table}

\paragraph{Primary comparison table.}

In table~\ref{tab:primary_comparisons}, all 24 primary comparisons can be seen in one place. Every row consists of the scenario and contrast, means of both conditions, the paired mean difference, 95\% confidence interval, Cohen's $d_z$, and raw and Holm-adjusted $p$-values. The comparison families in the table follow the order Formulation, Adaptation, Solver. This table contains only the primary results and secondary diagnostics are discussed separately.

The means shown as 0.0000 are exact zeros, except for B2 in Stationary and Capability Drift ($3.3 \times 10^{-5}$ and $3.2 \times 10^{-5}$). A ``---'' cell means that all 20 pairs are identical, so $d_z$ is not defined. The paired differences are sparse: The comparisons between the static and adaptive mechanism in the stationary scenario have 2 seeds where the first condition performs better for both solvers, 0 (B1--B3) and 1 (B2--B4) seeds where the second condition is better, and 18 (B1--B3) and 17 (B2--B4) tied seeds depending on the solver. The corresponding counts are 2/0/18 and 1/3/16 in Capability Drift, 10/0/10 and 10/0/10 in Task Shift, and 2/2/16 and 2/4/14 in Dependency Change. The first triplets are for B1--B3 and the second for B2--B4.


\section{Secondary Diagnostics}

These additional diagnostics distinguish between the orchestrator-internal interaction representation $\Theta_t$, the complete decision-time energy $E_t(X)$, and the external graph used only for initialization and evaluation. Representation error and state movement are no substitutes for external PPEE$_{10}$ and are not necessarily causally related. No multiplicity correction is applied across diagnostic tests.

Under the stationary environment scenario, the adaptive representation drifts away from the ground-truth (which does not change): mean $\|\Theta_t\|_F$ rises from 2.56 to about 4.91--4.94, while graph error rises from 0 to about 4.85--4.88 by episode 49. Also, mean $\|\kappa\|_F$ changes from zero to about 2.19--2.20. Comparing B3 to B1, the mean assignment churn differences are between $0.000$ and $+0.004$ across scenarios. In the stationary scenario, B4 churn is $0.005$ compared to $0.024$ for B2 (a difference of $-0.019$). The fraction of PPEE$_{10}=0$ (perfect orchestration) decreases from 1.00 (B1) and 0.95 (B2) to 0.90 in both adaptive orchestration mechanisms independent of the solver.

In the dependency change scenario, a contrasting pattern between representation accuracy and allocation performance can also be observed. While adaptive methods show directionally lower mean PPEE$_{10}$, adaptive-minus-static representation-error differences are approximately $+0.3408$ for B3--B1 and $+0.3491$ for B4--B2, with lower error for the static baseline in 13/20 and 14/20 paired seeds (exact $p=0.0383$ and $0.0343$). Thus, the directional reduction in excess energy under dependency change is not accompanied by an improved internal representation of the ground-truth interaction graph.

Recovery time is zero for every run under a 10\% threshold. This does not necessarily mean immediate recovery but can rather be attributed to the chosen scenario and condition configurations. Extended state and temporal plots, the PPEE distribution, and supplementary diagnostics appear in Appendix~\ref{fig:external_energy_trajectories}--\ref{fig:adaptation_diagnostics}. Based on the evidence, it is plausible that internal misalignment or over-adaptation, which have previously been identified as challenges \citep{casiraghi2021downside, alegre2021nonstationarity}, occurred in some of the tested scenarios, but it is not established that either of these caused the primary results.

\section{Discussion}

The results do not align with the simple expectation that adaptation would necessarily perform better. While static energy-based methods outperform the conventional greedy baseline in Stationary, Capability Drift, and Task Shift (though not in Dependency Change), adaptive variants do not show a robust general improvement over their static counterparts: there is no statistically significant difference in Stationary and Capability Drift after Holm correction, significantly higher PPEE$_{10}$ in Task Shift, and a directionally lower mean PPEE$_{10}$ in Dependency Change that is not statistically significant. Additionally, there is a possible decoupling between representation and performance: a directional reduction in allocation excess energy is not accompanied by a better internal representation of the external environment.

The adaptive mechanism estimates task interactions from its own observed assignment decisions and not from the ground truth. These estimates are then again used by the orchestrator to choose the following assignments, and those assignments are used for the next update. This couples the policy and its own results: assignments change $\Theta$, which changes the energy landscape and can again shape later assignments; but assignments can also change when the ground truth interaction graph does not (for example when task or agent embeddings change). Additionally, suboptimal assignments can cause the orchestrator's internal representation to drift away from the ground truth over time, though our experiments do not establish this feedback loop as the definitive cause of performance degradation in scenarios like Task Shift. In the stationary scenario, the adaptive mechanism drifts away from the ground truth, but this does not result in a statistically significant difference in PPEE$_{10}$ after correction.

The results of the dependency change scenario separate representation accuracy from allocation performance: in this scenario, the adaptive representation has higher error relative to the ground truth graph (nominal unadjusted $p=0.0383$ for B3--B1 and $p=0.0343$ for B4--B2; secondary unadjusted tests), while mean PPEE is directionally lower without being statistically significant after correction. Representation correctness therefore does not necessarily translate to allocation quality directly. This of course also does not mean that representation quality is generally unrelated to performance or that the adaptive and the static mechanism behave identically.

Under the tested scenarios, the assignment-derived joint update of $\Theta$ and $\kappa$ is not uniformly beneficial for allocation performance. The key challenge is determining how an update can distinguish real structural change from variation in the orchestrator's own assignments and in which cases representational change really improves the external allocation performance. Change detection, uncertainty-aware updates, and multi-step evidence accumulation are possible solutions to this \citep{canonaco2020nonstationarity,alegre2021minimumdelay,moens2019learning,wu2020bayesianallocation}, but there is not necessarily a simple, obvious solution. Particularly, adaptation after surprising environment changes in fast-paced multi-agent environments is a known challenging problem, also in energy-based formulations \citep{suri2022surprise}.

Additionally, the effects of adaptive orchestration may depend on problem size and complexity of the studied scenario \citep{choudhury2022dynamic,lenagh2015spatialqueuing,garcia2017scalable}. However, performance of adaptive orchestration mechanisms does not necessarily improve merely because the problem size increases. Previous work shows that the benefit also depends on the structural dependencies in the specific scenario and the ability of employed mechanisms to capture these without introducing overhead \citep{schneider2016teamwork}.


\section{Limitations}

\paragraph{Benchmark scope and problem size}

The mechanism is evaluated on $N=5$ agents, $M=10$ tasks, synthetic embeddings, and four specific scenarios. It is not a complete taxonomy of environmental-change scenarios (for example, scenarios with a gradually changing environment are not covered). Additionally, while the relatively small problem size enables execution of the benchmark in a reasonably short time on most machines, claims about the scaling behavior of the mechanism cannot be made.

\paragraph{Mechanism, baselines, and optimization budget}

$\Theta$ and $\kappa$ are updated together by the adaptive mechanism, so their separate effects cannot be identified. The $\kappa$-component is an internal memory vector and does not necessarily align with real agent capabilities. Also, because we initialize all energy-based conditions with the initial ground-truth interaction graph, learning dependencies from scratch is not evaluated. B0 is a formulation-level baseline rather than a one-factor ablation. Energy solvers use a 500-evaluation limit, matching the energy-evaluation budget but not runtime or total computation; conclusions do not concern unconstrained global optimization.

\paragraph{Metrics and statistical inference}

The primary metric PPEE$_{10}$ measures an absolute external-energy gap over episodes 25--34, not general task success, and is materially zero-inflated. Recovery time is always zero with a 10\% threshold (which does not necessarily mean immediate recovery). Inference uses 20 seeds, exact paired sign-flip tests whose validity requires sign exchangeability/symmetry under the null, separate Holm correction within three eight-test families, and paired $t$ intervals. Scenario-wise patterns are not a formal adaptation-by-regime interaction test. Diagnostic tests are exploratory and uncorrected across diagnostic tests.

\section{Conclusion}

In our experiment, the adaptive version of the energy-based orchestration mechanism did not consistently outperform the static version. PPEE$_{10}$ was not significantly lower for the adaptive mechanism in the stationary and the capability drift scenarios. In the task shift scenario, adaptation had a significant negative effect on PPEE$_{10}$. In the last scenario, Dependency Change, the improvement measured for the adaptive mechanism was not statistically significant. Interestingly, a less accurate representation of the changed external task--task dependency graph by the adaptive orchestrator did not result in worse allocation performance. Both solvers showed similar performance on the energy function used by the studied mechanism.

Possible next steps are a structured investigation of the scaling behavior of the mechanism as well as the allocation performance in different and/or more complex scenarios (e.g. scenarios with multiple perturbations or gradual dependency change). Also, a controlled comparison of different possible methods to reduce unnecessary drift in the adaptive representation could help improve allocation quality. Finally, it would be interesting to see whether computing the adaptive update from execution feedback could improve allocation quality and what the trade-offs are.


\bibliographystyle{plainnat}
\bibliography{references}

\appendix

\section{Additional Diagnostic Figures}

\begin{figure}[H]
\centering
\includegraphics[width=0.95\linewidth]
{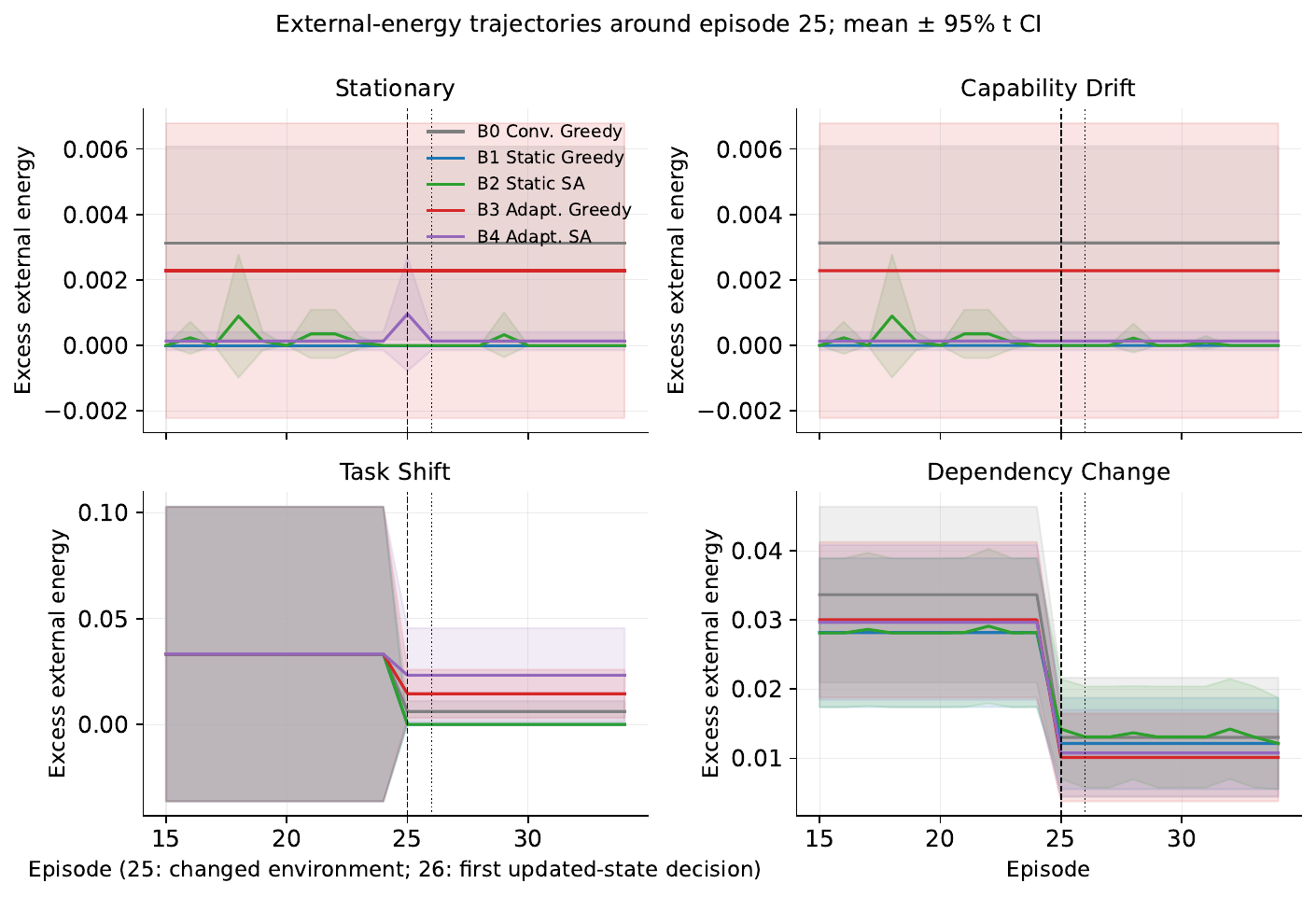}
\caption{External-energy excess trajectories around the environmental boundary.
Curves show means with 95\% $t$-based confidence intervals over seeds. Episode
25 is the first episode in the changed environment and is solved with the
pre-change state. Thus, the update from $X_{25}$ first affects episode 26.}
\label{fig:external_energy_trajectories}
\end{figure}

\begin{figure}[H]
\centering
\includegraphics[width=0.95\linewidth]
{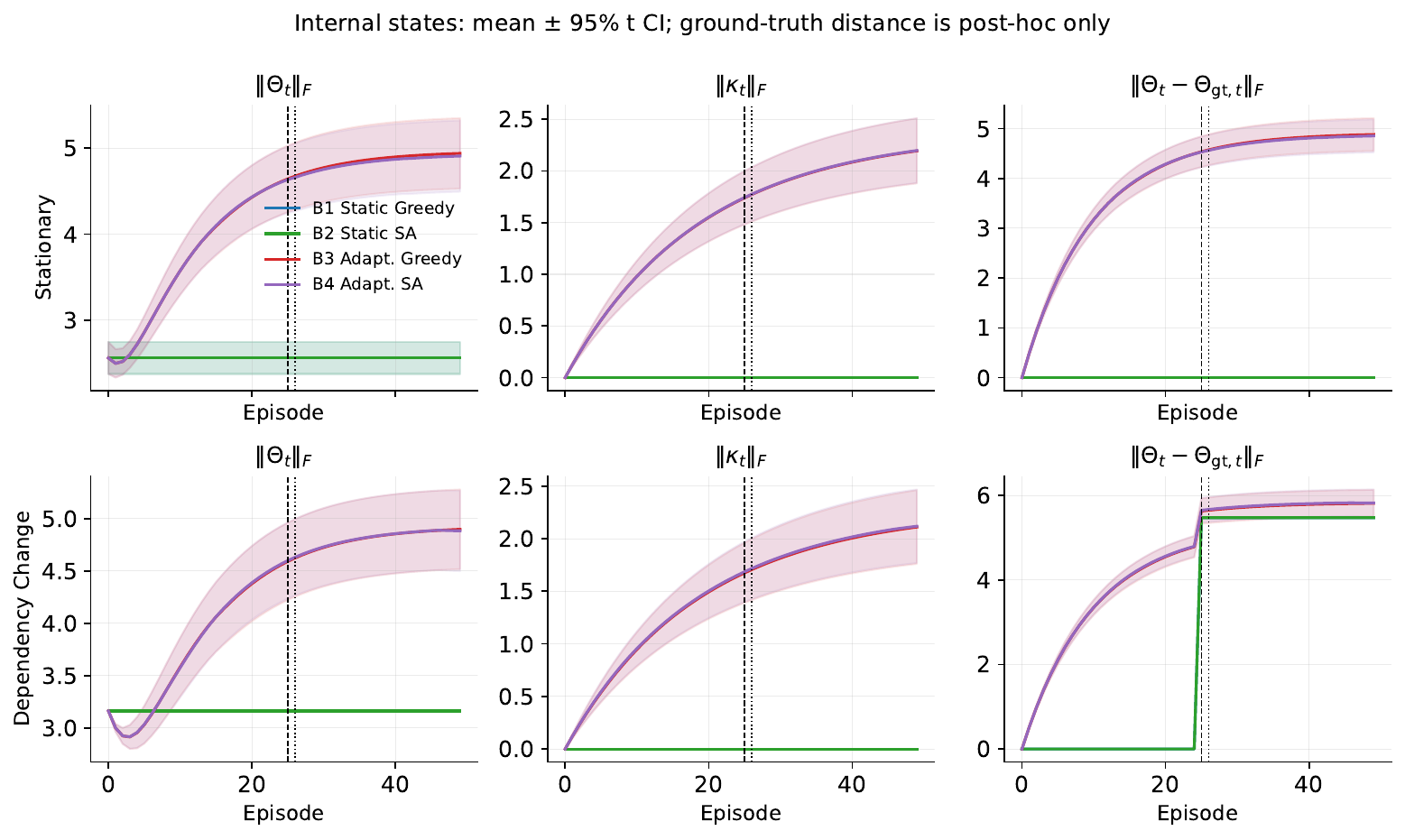}
\caption{Secondary internal-state diagnostics for Stationary and Dependency
Change. Curves show means with 95\% $t$-based confidence intervals over seeds.
The distance to the ground-truth interaction structure is post-hoc and is not
available to the adaptive update. Episode 25 is solved with the pre-change
state; episode 26 is the first decision using the state updated from $X_{25}$.}
\label{fig:internal_states}
\end{figure}

\begin{figure}[H]
\centering
\includegraphics[width=0.95\linewidth]
{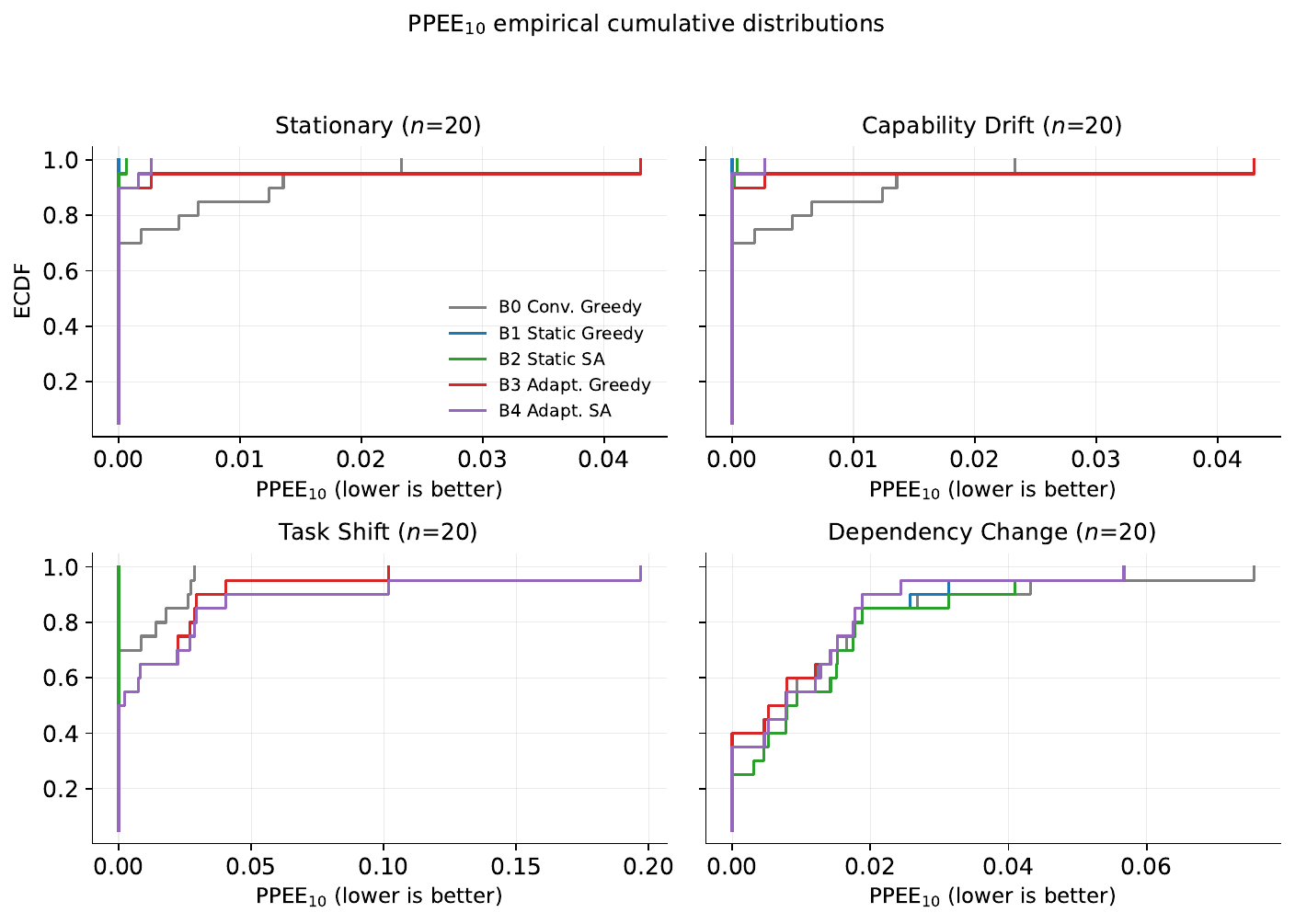}
\caption{Empirical cumulative distributions of the primary PPEE$_{10}$ outcome
by scenario and condition ($n=20$ seeds per cell). The jump at zero exposes
the zero-inflation of the primary outcome; lower PPEE$_{10}$ is better.}
\label{fig:ppee_ecdf}
\end{figure}

\begin{figure}[H]
\centering
\includegraphics[width=0.95\linewidth]
{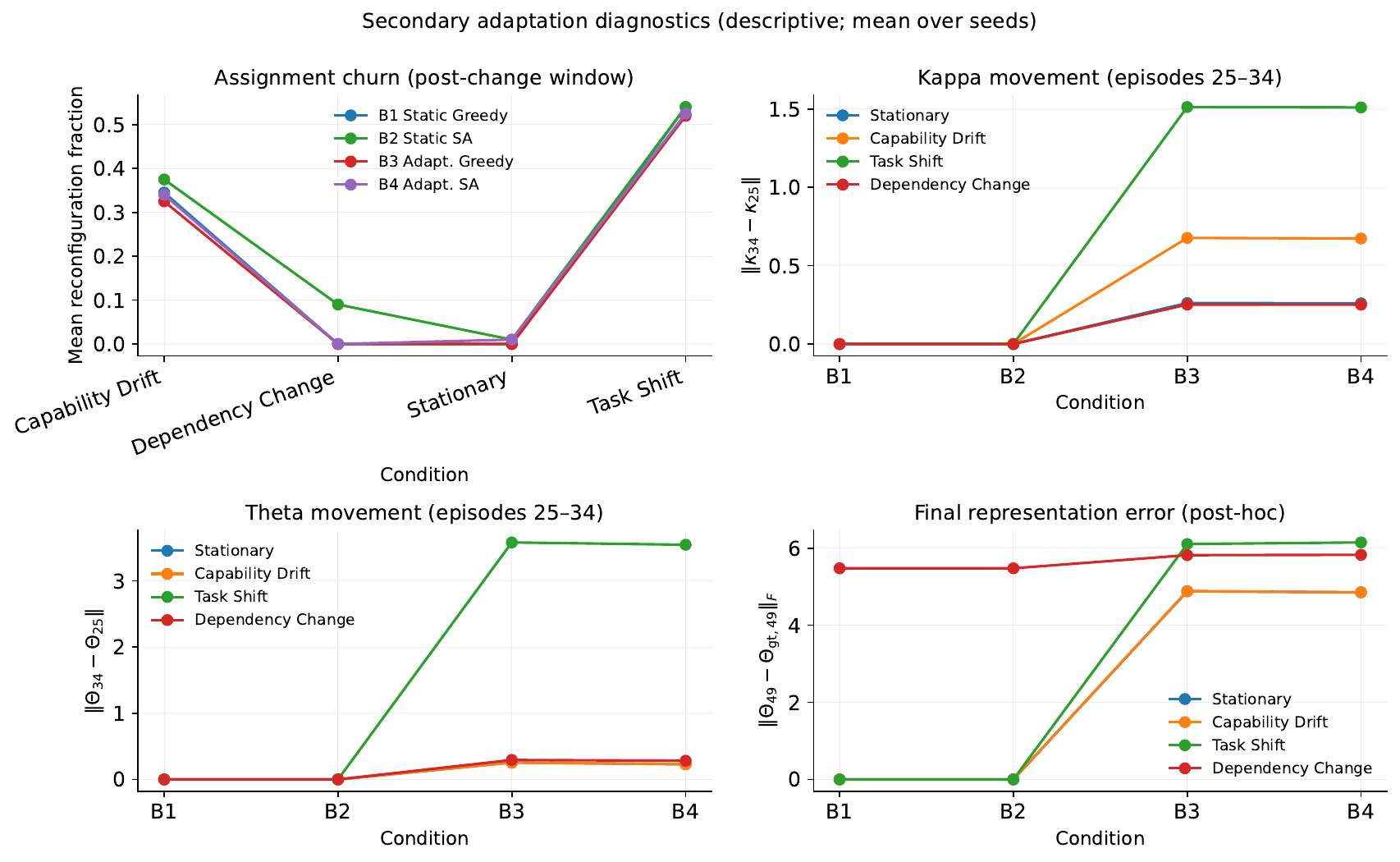}
\caption{Secondary, descriptive adaptation diagnostics: assignment churn,
$\Theta$ movement, $\kappa$ movement, and final representation error. Summary of internal behavior.}
\label{fig:adaptation_diagnostics}
\end{figure}


\section{Supplementary Mechanism Experiments}

We also conducted separate synthetic open-loop mechanism experiments independently from the closed-loop allocation benchmark to examine the behavior of alternative $\Theta$ updates in isolation, specifically studying representational drift and adaptation speed under controlled synthetic observations.

In a 20-seed ablation we compared the dynamic update to another mechanism which is designed to separate persistent changes from noise for adapting the internal interaction representation. Scaling updates according to the consistency of the observed signals substantially reduced drift in stationary conditions compared with an always-on dynamic update (mean Phase-I drift: 0.00211 vs. 0.30632). This is achieved by giving less weight to temporary variations and more weight to changes that persist over multiple episodes. However, this comes at the cost of slower adaptation after a structural change occurred: in a controlled A-to-B transition, the Persistent-Dynamic mechanism takes an average of 13.4 episodes to reach similarity with the ground-truth under a specified threshold while the always-on dynamic mechanism only takes 7.0 on average. Despite this slower response time, at the end of the experiment, the Persistent-Dynamic mechanism ends up closer to the changed external interaction structure (final distance: 0.050 vs. 0.433). Therefore, it can reduce drift under stationary conditions while still being able to adapt to changes in the environment, but slower than the always-on $\Theta$ update.

Another option is to use a change-gated dynamic update mechanism: adaptive updates are only allowed when a change passes a specified gate threshold. When the update decisions are consistent again, adaptive updates are no longer allowed. The tested gate can react quickly to structural changes: with a gate parameter of $K=2$, activation happens after an average of 0.65 episodes following the change. However, under stationary conditions there is still a substantial amount of drift (mean drift: 0.1902), as variations in the observations of the own assignments can activate the gate even if the underlying external structure does not change. Also, the gate can stop adaptation too early because the new observation might already appear sufficiently consistent even if the internal representation has not yet fully recovered towards the ground-truth structure. This results in a longer time to reach similarity with the ground-truth structure under the same threshold as in the first experiment: with the Change-Gated mechanism it takes an average of 23.6 episodes (compared to 13.4 and 7.0 for both mechanisms in the experiment above). These results illustrate the difficulty of distinguishing genuine structural changes from ordinary observation variation and of determining when an adaptive update should stop. This is of course specific to the tested setting.

A state-gated mechanism was also evaluated to explore whether state-based freezing could prevent unwanted updates. This mechanism adds explicit discrete states (such as stable, adapting, and converged) to the Persistent-Dynamic mechanism using heuristic thresholds. In an A-to-B experiment without observation noise, the mechanism enters a converged state after episode 38 and stops updating before fully reaching the ground-truth, leaving a mean remaining distance of approximately 0.071 (compared to 0.008 for Persistent-Dynamic, which keeps updating). However, because the gating logic relies on fixed distance and change thresholds, its behavior depends strongly on the scale of the co-assignment observations: under unnormalized evidence with observation noise (probability 0.20), noise fluctuations repeatedly trigger the gate, leading to elevated stationary drift (mean drift: 0.1450 vs. 0.0128 for Persistent-Dynamic). Thus, fixed threshold gating can stop adaptation prematurely in clean settings while remaining vulnerable to false triggers under noise unless thresholds are explicitly scaled.

Residual Learning addresses premature convergence by allowing small adjustments to continue after the converged state is entered. In the noise-free A-to-B transition, adding a residual learning rate of $\eta=0.01$ decreases the mean final distance from approximately 0.071 to 0.057. When observation noise is present (probability 0.20), the mean final distance after change is approximately 0.310 with residual updates compared to 0.311 for the frozen gate, while stationary drift remains at approximately 0.1450. Adding an additional residual step can therefore reduce residual representation error in converged states under clean conditions, but it does not resolve the sensitivity of fixed gating thresholds to noisy observations. This trade-off is specific to the evaluated synthetic setup.

Together, these supplementary mechanism experiments suggest that simple consistency signals, fixed threshold gates, and residual updates involve inherent trade-offs between stability and responsiveness. Fixed thresholds in particular are sensitive to observation scale and noise, which can cause either premature freezing or false adaptation. Importantly, these findings reflect open-loop synthetic representation dynamics rather than closed-loop allocation performance, and none of the tested variations provides a universally superior update mechanism for the closed-loop setting.


\section{Example implementation with LLM calls}

A recent application for MRTA is multi-agent systems in which LLMs act as agents. Because this work was motivated by this application, we include a small-scale transfer example that uses the same orchestration mechanisms that are evaluated in the primary benchmark (as the solver, we use only SA). The orchestrators assign tasks to simulated agents. An LLM generates the trace for solving the task, but these traces are not executed in a real environment. Instead, task success is either evaluated deterministically or with another LLM acting as a judge, depending on the task type. Since this is an example and not a benchmark, we do not use multiple seeds or statistically corrected results. The scenario consists of four agents specialized in different software engineering roles. All orchestrators operate with 24 tasks in 3 phases (8 per phase) and 2 episodes per phase, resulting in 48 task executions per orchestrator. For the LLMs, we use models from the Google AI Studio free tier (gemini-3.5-flash-lite, gemini-3.1-flash-lite, and gemma-4-26b-a4b-it for the agents; gemini-3.8-flash for the LLM-as-judge evaluator).


\section{Benchmark code and reproduction}
The source code for the implementation of the energy function, the adaptive mechanism, the baselines and the benchmark as well as all additional experiments, analysis scripts and the example LLM-implementation are available on GitHub: https://github.com/vetterjulius/agents-as-energy-landscapes. If you wish to reproduce the results or the figures, please follow the instructions in the repository's README.md file.


\section{Disclosure}
In the process of creating this paper, the following large language models (LLMs) were used: gpt-5.6-luna, gpt-6-luna, claude-sonnet-4-6, gemini-3.8-flash, gemini-3-pro (Google Jules). These models assisted with the following tasks: ideation, literature review, mathematical formulation, code implementation, English grammar assistance, quality assurance.

The author remains responsible for all contents in or related to this paper and no LLM-generated content was used without proper review.

\end{document}